\documentclass[letterpaper]{article} % DO NOT CHANGE THIS
\usepackage{aaai2027}  % DO NOT CHANGE THIS
\usepackage[hyphens]{url}  % DO NOT CHANGE THIS
\usepackage{graphicx} % DO NOT CHANGE THIS
\usepackage{natbib}  % DO NOT CHANGE THIS AND DO NOT ADD ANY OPTIONS TO IT
\usepackage{caption} % DO NOT CHANGE THIS AND DO NOT ADD ANY OPTIONS TO IT
\usepackage{algorithm}
\usepackage{algorithmic}

\usepackage{subfigure}
\usepackage{graphicx}
\usepackage{color}
\usepackage{booktabs}
\usepackage{mathrsfs}
\usepackage{amsmath} 
\usepackage{amsfonts}
\usepackage{tikz}
\usepackage{array}
\usepackage{multirow}
\usepackage{makecell}
\usepackage[utf8]{inputenc}
\usepackage{amssymb}

\usepackage{newfloat}
\usepackage{listings}
\DeclareCaptionStyle{ruled}{labelfont=normalfont,labelsep=colon,strut=off} % DO NOT CHANGE THIS
\floatstyle{ruled}
\newfloat{listing}{tb}{lst}{}
\floatname{listing}{Listing}

\usepackage{booktabs}

\title{FiGen: Fine-Grained Generation for Interaction-Enhanced Pre-Ranking in Short-Video Search}

\author {
    Xiaohua Qi\textsuperscript{\rm 1}\equalcontrib, 
    Zan Li\textsuperscript{\rm 1}\equalcontrib, 
    Xiaoze Jiang\textsuperscript{\rm 1}\corresponding, 
    Jingwei Zhuo\textsuperscript{\rm 2}\corresponding, 
    Kaiqiao Zhan\textsuperscript{\rm 1}, 
    Xuanping Li\textsuperscript{\rm 1}
}
\affiliations {
    \textsuperscript{\rm 1}Kuaishou Technology, Beijing, China \\
    \textsuperscript{\rm 2}Unaffiliated, Beijing, China \\
    \{qixiaohua03, lizan07, jiangxiaoze, zhankaiqiao, lixuanping\}@kuaishou.com,   zhuojw10@gmail.com
}

\begin{document}

\maketitle

\begin{abstract}
Short-video search pre-ranking must score thousands of candidate videos per query under strict latency constraints. The prevailing two-tower architecture, though efficient, lacks early cross-side interaction and struggles to capture query-conditioned matching signals. Existing interaction-enhanced methods mostly follow a discriminative alignment paradigm that fits one tower toward averaged representations, which weakens fine-grained supervision and obscures the inherent semantic diversity among relevant videos. We propose FiGen, a Fine-grained Generative alignment framework that reformulates cross-tower alignment as conditional generation. FiGen employs bidirectional Q2V and V2Q generators to synthesize fine-grained candidate-level representations with Inter-Level semantics and Intra-Level variations, together with target-aware cross-attention to aggregate the most informative generated semantics for late interaction, injecting rich cross-side information without compromising two-tower efficiency. Experiments on public and industry benchmarks, as well as online A/B testing on Kuaishou Search, show that FiGen significantly outperforms strong baselines. It consistently improves user satisfaction and has been deployed to serve hundreds of millions of active users daily.
\end{abstract}

\section{Introduction}

Modern industrial search systems typically adopt a cascaded architecture consisting of recall, pre-ranking, and ranking stages~\cite{ma2021towards, xie2026crops, li2026dsid}. The recall stage retrieves thousands of candidate items from a massive corpus, while the final ranker applies expressive but computationally expensive models to a much smaller set~\cite{wang2021dcn, li2025unidex}. Between them, pre-ranking serves as a crucial efficiency--effectiveness trade-off layer: it must score a large candidate pool under strict latency constraints and pass only hundreds of promising items to downstream ranking~\cite{xu2024optimizing}. Consequently, pre-ranking models must simultaneously preserve the deployment efficiency required by large-scale serving and capture sufficiently rich query--item matching signals~\cite{yang2025hit}.

\begin{figure}[t]
    \centering
    \includegraphics[width=1.0\linewidth]{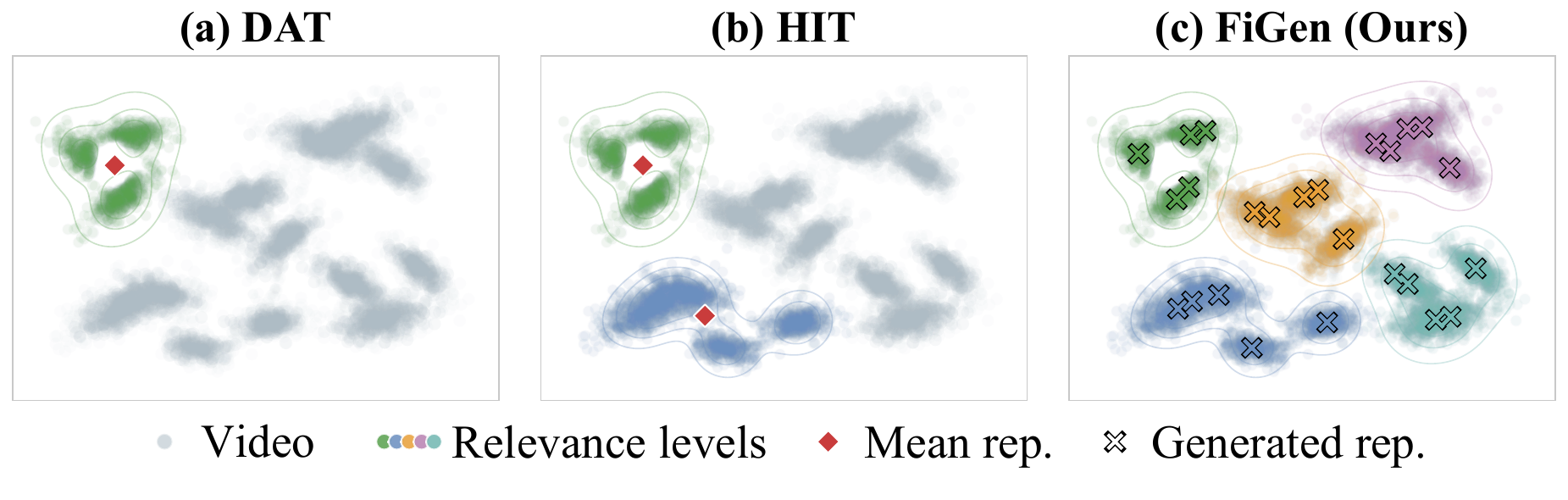}
    \caption{
    Comparison of interaction-enhanced pre-ranking paradigms. Points represent query-relevant videos. Darker areas indicate denser semantic clusters.  
\emph{Discriminative alignment}: (a) DAT aligns with the positive average, and (b) HIT incorporates both positive and negative averages.  
\emph{Generative alignment}: (c) FiGen generates fine-grained representations with Inter-Level semantics (colors) and Intra-Level variations (crosses).
        }
    \label{fig:idea}
\end{figure}

The two-tower architecture has become the standard solution for pre-ranking because it encodes query and item sides separately, allowing item representations to be pre-computed offline and online inference to be reduced to lightweight matching~\cite{huang2013dssm, yang2025hit}. However, this efficiency comes at the cost of early cross-side interaction: each side is encoded before seeing the other, making it difficult to capture query-specific item semantics and fine-grained matching signals~\cite{humeau2019poly}. This limitation is particularly pronounced in short-video search, where videos relevant to the same query often vary substantially in user intent and content style~\cite{wei2022intelligent}.

Recent studies have explored several ways to improve interaction in two-tower pre-ranking. Some methods introduce all-to-all feature crossing by abandoning or weakening tower decoupling~\cite{cheng2016wide,song2019autoint,wang2020cold}, but their computational cost is often prohibitive for large-scale candidate scoring. Others enhance late interaction, such as Poly-Encoder~\citep{humeau2019poly} and IntTower~\citep{li2022inttower}, which improve matching after independent tower encoding but cannot fully recover the early cross-side information lost during separate encoding. 
A more direct approach to interaction-enhanced methods lets the two towers learn from each other during training. DAT~\cite{yu2021dual}, illustrated in Figure~\ref{fig:idea}(a), follows this idea as a form of \emph{discriminative alignment}: it fits the query representation to positive video representations from the other tower. As a result, the learned query representation tends to approach the average representation of relevant videos. This strategy is reasonable when relevant videos are semantically similar and can be summarized by a single average representation. In short-video search, however, videos relevant to the same query often cover different user intents and content styles, forming multiple semantic clusters. A single average representation may then lie between clusters or be biased toward the largest one. HIT~\citep{yang2025hit} further adds a negative representative target, as shown in Figure~\ref{fig:idea}(b), but both its positive and negative targets are still average representations. Overall, existing methods summarize diverse relevant videos with averaged representations, which not only weakens fine-grained supervision but also collapses the inherent semantic diversity among relevant videos.

To overcome these limitations, we propose FiGen, a \textbf{Fi}ne-grained \textbf{Gen}erative alignment framework for interaction-enhanced pre-ranking in short-video search. Unlike DAT and HIT, which fit queries toward averaged representations, FiGen performs \emph{generative alignment}: it generates multiple fine-grained video representations for the different videos that may match the same query. Firstly, for a given query, videos are grouped into distinct levels based on their relevance. Next, FiGen generates fine-grained and diverse representations from two complementary perspectives. Through \emph{Inter-Level} generation, it creates representations that capture nuanced relevance levels, moving beyond a simple binary positive/negative classification. Meanwhile, through \emph{Intra-Level} generation, it generates diverse representations within each relevance level, effectively modeling the one-to-many relationship between queries and videos. As visualized in Figure~\ref{fig:idea}(c), FiGen models both Inter-Level semantics (different colors) and Intra-Level diversity (same-color crosses), rather than collapsing diverse relevant videos into a single averaged representation. 
Concretely, FiGen instantiates this \emph{generative alignment} with bidirectional conditional variational autoencoder (CVAE)~\cite{sohn2015cvae} generators and target-aware attention. Given a query or video, the Query-to-Video (Q2V) and Video-to-Query (V2Q) generators synthesize opposite-side matching representations, where relevance labels guide Inter-Level generation and latent variables introduce Intra-Level variations. Target-aware cross-attention then selects and aggregates the most informative generated semantics for late interaction. In this way, FiGen enriches both towers with Inter-Level and Intra-Level cross-side information while preserving two-tower inference efficiency.

In summary, this work makes three main contributions: 

(1) We revisit interaction-enhanced pre-ranking and show that prevailing \emph{discriminative alignment} methods are fundamentally limited by their reliance on average representations, which cannot adequately capture the multiple semantic clusters commonly observed in short-video relevance.  

(2) We propose FiGen, a \emph{generative alignment} framework for interaction-enhanced pre-ranking, which is built on bidirectional CVAE generators and target-aware cross-attention and generates fine-grained matching representations for adaptive query--video matching. 

(3) Extensive experiments confirm that FiGen achieves state-of-the-art performance on public and industry benchmarks. Following its deployment on Kuaishou Search, it has consistently enhanced user satisfaction.

\section{Related Work}

Pre-ranking filters thousands of recalled candidates for the final ranker under strict latency. The two-tower architecture is widely adopted here because item representations are pre-computed offline, reducing online serving to efficient query--item matching \cite{huang2013dssm}. This efficiency comes from decoupled encoding: the two towers encode inputs separately, making it hard to capture query-specific item semantics. The central challenge is thus to enrich cross-side interaction without sacrificing two-tower efficiency. 
Existing methods address this challenge from different directions, each with a trade-off. Full-interaction models such as COLD \cite{wang2020cold} improve expressiveness through pairwise online computation, which is costly at search scale. Post-encoding interaction methods \cite{yan2024ranktower,yu2025fit} refine matching after independent encoding, but cannot recover the early cross-side information lost during separate encoding. Early-alignment methods such as DAT \cite{yu2021dual} and HIT \cite{yang2025hit} are closer to our setting, letting the two towers learn from each other during training. Yet they remain discriminative: DAT aligns one tower with positive signals from the other, while HIT further adds positive and negative representative vectors. Both rely on average representations, which over-smooth supervision when relevant videos form multiple semantic clusters and limit fine-grained relevance modeling.

This motivates a generative view of cross-side interaction: instead of fitting an averaged representation, generative modeling produces multiple matching representations reflecting the diversity of relevant videos. Recent generative search methods show this from complementary angles: LLM-based methods such as CroPS~\cite{xie2026crops} and GPL~\cite{bi2026gpl} generate samples or pseudo-labels for supervision, whereas diffusion-based methods generate or denoise intent and retrieval representations. Yet they are not efficient early-interaction mechanisms for pre-ranking: the former mainly improves offline supervision, and the latter often requires iterative denoising or auxiliary features~\cite{qi2025data}.  
FiGen therefore integrates generation directly into the pre-ranking architecture, adopting bidirectional Q2V and V2Q generators~\cite{sohn2015cvae} to generate fine-grained matching representations inside the two-tower model. Relevance labels control Inter-Level generation, latent variables capture Intra-Level variations, and the decoder produces these representations non-iteratively for efficient serving. FiGen thus enables fine-grained early interaction while preserving the pre-computation advantage required by large-scale search. 
Other work explores unified generative models for retrieval and pre-ranking~\cite{wang2025lad,chen2025unisearch,yang2026agr}, while FiGen focuses on fine-grained query–video interaction within a two-tower pre-ranker.

\section{Preliminaries}
\label{sec:preliminaries}

\subsection{Session-Based Training Data Organization}
\label{subsec:session-ranking}

Training data are organized as search sessions. Each session corresponds to one request and consists of the query-user context and a set of candidate videos. In industrial search systems, candidates are typically sourced from various stages of recall and ranking, such as pre-ranking, final ranking, exposure, and user feedback. These candidates are accompanied by feedback signals of varying strengths. Therefore, candidates within the same session naturally exhibit multi-level relevance. For clarity, we describe the formulation on one session and omit the session index. A session is denoted as
\begin{equation}
    \mathcal{S}=
    \bigl(x_q,
    \{(x_{v_i},r_i,\{y_{i,t}\}_{t\in\mathcal{T}})
    \}_{i=1}^{M}\bigr),
    \label{eq:session}
\end{equation}
where $x_q$ is the query-user feature, $x_{v_i}$ is the $i$-th candidate video feature, and $M$ is the number of candidates. The variable $r_i\in\mathcal{R}$ denotes the relevance level of candidate $i$, where $\mathcal{R}=\{0,\ldots,R-1\}$ is ordered. Following CroPS~\cite{xie2026crops}, each level is a fused signal jointly reflecting candidate origin and consumption feedback rather than textual relevance alone. We use $\mathcal{T}$ for the set of behavior targets, e.g., click, like, follow, and long-view, and $y_{i,t}$ for the label of candidate $i$ on target $t$.

\subsection{Two-Tower Backbone}
\label{subsec:backbone}

The backbone is an efficient two-tower pre-ranking model. Query-user features $x_q$ and candidate video features $x_{v_i}$ are mapped into tower inputs $X_Q$ and $X_{V_i}$, and then encoded into $d$-dimensional representations $E_Q$ and $E_{V_i}$.

Because $E_{V_i}$ is query-independent, video representations can be pre-computed offline. Online serving only computes $E_Q$ and applies a lightweight late-interaction module to each candidate:
\begin{equation}
    (a_i,\{o_{i,t}\}_{t\in\mathcal{T}})
    =h_{\mathrm{LI}}(E_Q,E_{V_i}).
    \label{eq:late-interaction}
\end{equation}
Here, $a_i$ is the ranking logit and $o_{i,t}$ is the logit for behavior target $t$. Such decoupled encoding ensures serving efficiency but restricts early cross-side interaction, since each tower representation is learned before observing the semantic state of the other side.

\subsection{Backbone Training Objectives}
\label{subsec:backbone-objectives}
The backbone is optimized by combining session-wise ranking and multi-target behavioral prediction (XTR)~\cite{xie2026crops,yang2025hit}: ranking preserves ordered relevance across levels while XTR calibrates per-target estimates.

\paragraph{InfoNCE Ranking Loss.}
\label{para:infonce-loss}
For a session $\mathcal{S}$, lower-level candidates are negatives for a higher-level candidate. The negative set of candidate $i$ is
\begin{equation}
    \mathcal{N}_i=
    \{j\mid r_i>r_j\}.
    \label{eq:negative-set}
\end{equation}
The session-wise contrastive ranking loss is formulated as
\begin{equation}
    \mathcal{L}_{\mathrm{InfoNCE}}(\mathcal{S})
    =-\frac{1}{M}
    \sum_{i=1}^{M}
    \log
    \frac{\exp(a_i/\tau)}
    {
    \sum\limits_{j \in \{i\} \cup \mathcal{N}_i} \exp(a_j/\tau)
    },
    \label{eq:infonce}
\end{equation}
where $\tau$ is the temperature hyper-parameter. This loss preserves the ordered preference structure by encouraging higher-level candidates to receive larger logits than lower-level candidates within the same session.

\paragraph{Multi-Target Behavioral Loss.}
\label{para:xtr-loss}
For auxiliary behavior prediction, we adopt binary cross-entropy over all candidates and targets:
\begin{equation}
    \mathcal{L}_{\mathrm{xtr}}(\mathcal{S})
    =\frac{1}{M}
    \sum_{i=1}^{M}\sum_{t\in\mathcal{T}}
    \mathrm{BCE}(y_{i,t},\hat{y}_{i,t}),
    \qquad
    \hat{y}_{i,t}=\sigma(o_{i,t}).
    \label{eq:xtr-loss}
\end{equation}

\paragraph{Overall Main Objective.}
\label{para:main-objective}
The overall backbone objective for session $\mathcal{S}$ is
\begin{equation}
    \mathcal{L}_{\mathrm{main}}(\mathcal{S})
    =\mathcal{L}_{\mathrm{InfoNCE}}(\mathcal{S})
    +\mathcal{L}_{\mathrm{xtr}}(\mathcal{S}).
    \label{eq:main-loss}
\end{equation}

\section{Methodology}
\label{sec:methodology}

\begin{figure*}[t]
\centering
\includegraphics[width=1.0\textwidth]{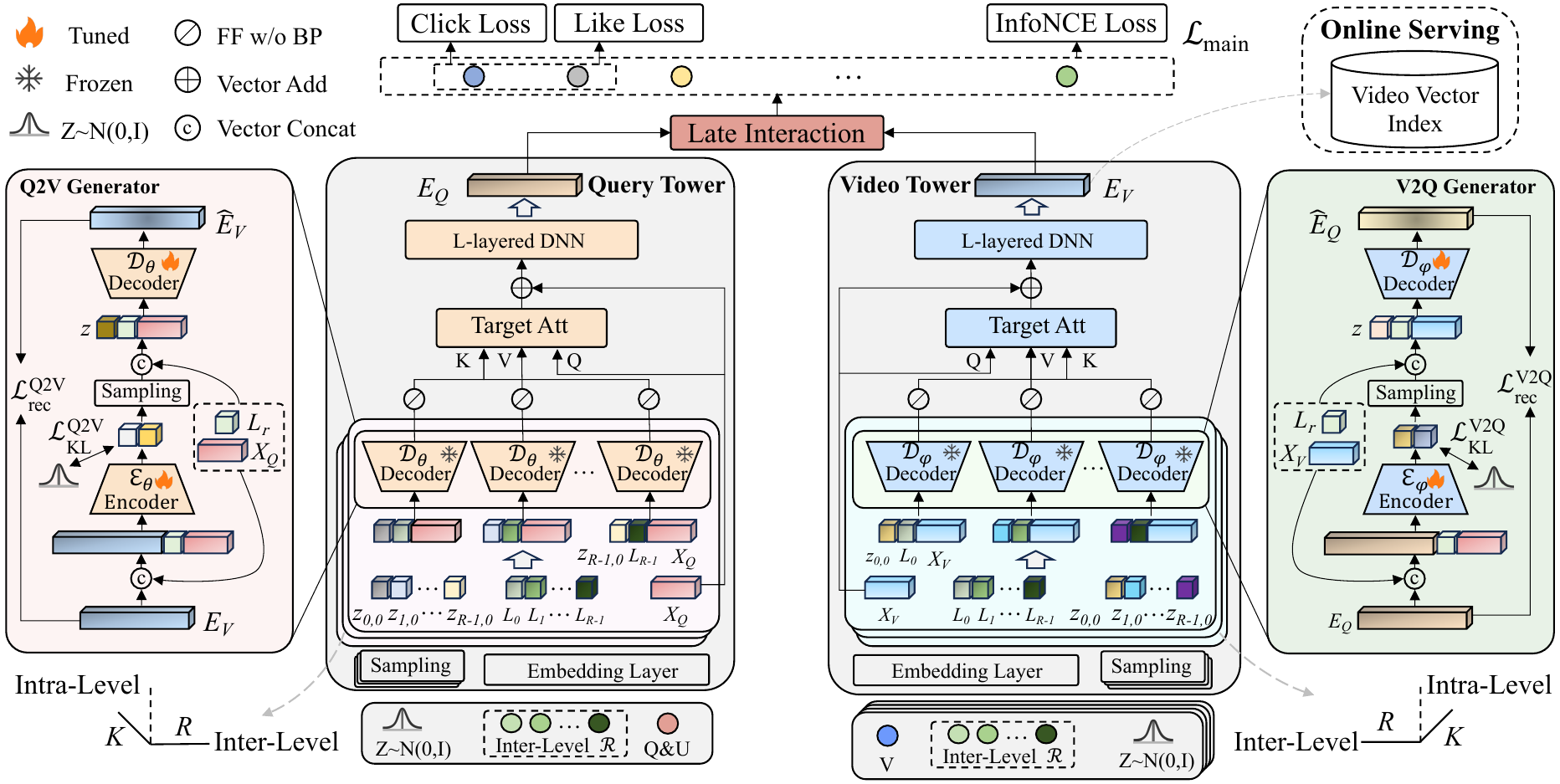}
\caption{Overall architecture of \textbf{FiGen}. Q2V and V2Q generators learn bidirectional generative alignment with reconstruction and KL losses. In the towers, frozen decoders form an $R\times K$ generated grid: Inter-Level generation enumerates relevance embeddings $L_0,\ldots,L_{R-1}$, while Intra-Level generation samples $K$ latent variables within each level. Target-aware attention aggregates generated semantics before late interaction and multi-task losses.}
\label{fig:figen_pipeline}
\end{figure*}

As illustrated in Figure~\ref{fig:figen_pipeline}, FiGen augments the two-tower backbone with bidirectional generators and target-aware attention, enabling early cross-side semantics without breaking decoupled serving.

\subsection{Generator}
\label{subsec:conditional-generator}

FiGen uses bidirectional Q2V and V2Q conditional variational autoencoder (CVAE) generators to realize generative alignment. We present the Query-to-Video (Q2V) direction, which generates video-side representations conditioned on query-side inputs. The Video-to-Query (V2Q) direction is symmetric.

\subsubsection{Inter-Level Generation.}
\label{subsubsec:inter-level-generation}

A single positive/negative distinction is too coarse to capture the varying matching strengths within a search session. To preserve this fine-grained relevance structure, FiGen leverages the ordered relevance levels in the session data and assigns each level $r\in\mathcal{R}$ a learnable embedding $L_r\in\mathbb{R}^{d_l}$ that conditions generation on the corresponding relevance semantics.

\paragraph{\normalfont\itshape Training.}
During training, candidate $i$ adopts its relevance label $r_i$ as the Inter-Level condition. Let $\mathcal{E}_\theta$ denote the Q2V encoder, which infers the posterior mean $\boldsymbol{\mu}_i$ and log-variance $\log\boldsymbol{\sigma}_i^2$ from the query representation $X_Q$, the candidate video representation $E_{V_i}$, and the level embedding $L_{r_i}$:
\begin{equation}
    (\boldsymbol{\mu}_i,\log\boldsymbol{\sigma}_i^2)
    =\mathcal{E}_\theta\bigl([X_Q;E_{V_i};L_{r_i}]\bigr).
    \label{eq:encoder-posterior}
\end{equation}
The latent code $z_i$ is sampled by reparameterization, where $\boldsymbol{\epsilon}_i$ is standard Gaussian noise and $\odot$ denotes element-wise multiplication:
\begin{equation}
    z_i=\boldsymbol{\mu}_i
    +\boldsymbol{\sigma}_i\odot\boldsymbol{\epsilon}_i,
    \qquad
    \boldsymbol{\epsilon}_i\sim\mathcal{N}(\mathbf{0},\mathbf{I}).
    \label{eq:reparameterization}
\end{equation}
Let $\mathcal{D}_\theta$ denote the Q2V generator decoder. It maps the latent code $z_i$, together with the query representation $X_Q$ and level condition $L_{r_i}$, to the reconstructed video-side representation:
\begin{equation}
    \widehat{E}_{V_i}
    =\mathcal{D}_{\theta}\bigl(z_i,[X_Q;L_{r_i}]\bigr).
    \label{eq:posterior-decoding}
\end{equation}

\paragraph{\normalfont\itshape Inference.}
At inference, the decoder $\mathcal{D}_\theta$ is frozen and the candidate representation $E_{V_i}$ is unavailable. FiGen therefore enumerates each level embedding $L_r$ and combines it with the current query representation $X_Q$ and a latent code $z_{r,0}\sim\mathcal{N}(0,I)$ sampled from the Gaussian prior (see the Sampling module in Fig.~\ref{fig:figen_pipeline}). In this way, changing $L_r$ moves generation along the Inter-Level axis.

\subsubsection{Intra-Level Generation.}
\label{subsubsec:intra-level-generation}

Intra-Level generation further captures semantic variation among candidates that share the same relevance level.

\paragraph{\normalfont\itshape Training.}
Within a session, videos assigned to the same relevance level can still differ in intent, topic, or content style. Since the level embedding $L_{r_i}$ only fixes the relevance level, these remaining differences have to be explained by the latent code $z_i$. During training, $z_i$ is sampled from the posterior in Eq.~\eqref{eq:reparameterization}: it captures the Intra-Level variation specific to each candidate and guides $\widehat{E}_{V_i}$'s  (as defined in Eq.~\eqref{eq:posterior-decoding}) reconstruction.

\paragraph{\normalfont\itshape Inference.}
At inference, for each relevance level $r\in\mathcal{R}$, FiGen draws $K$ latent codes from the Gaussian prior and decodes $K$ representations under the same level:
\begin{equation}
\begin{aligned}
    \widehat{E}_{V}^{(r,k)}
    &=\mathcal{D}_{\theta}\bigl(z_{r,k},[X_Q;L_r]\bigr), \\
    z_{r,k}&\sim\mathcal{N}(\mathbf{0},\mathbf{I}),
    \quad r\in\mathcal{R},\; k=0,\ldots,K-1.
\end{aligned}
    \label{eq:prior-decoding}
\end{equation}
Here \(z_{r,k}\) denotes the latent sample with index \(k\) at level \(r\). As illustrated by the two axes in Fig.~\ref{fig:figen_pipeline}, enumerating $L_r$ spans the Inter-Level axis ($R$ levels) while sampling $z_{r,k}$ spans the Intra-Level axis ($K$ variants), so the two jointly form an $R\times K$ grid. Flattening $(r,k)$ into $c$ then yields the generated set $\{\widehat{E}_{V}^{(c)}\}_{c=1}^{C}$. In this way, FiGen captures both Inter-Level relevance differences and Intra-Level semantic variations. To make serving deterministic, we seed the random generator with a hash of $X_Q$ and draw the entire sequence of $R\times K$ latent codes from it, so that the same request always produces identical outputs. 

Notably, the true relevance level $r$ is never fed to the towers, so the query tower's generated grid depends only on $X_Q$. Both training and inference therefore reuse the same hash-of-$X_Q$ seed to sample an identical grid, which the towers consume with the frozen decoder detached via stop-gradient. This keeps the tower-side input consistent across the two stages.

\subsection{Target-Aware Attention Aggregation}
\label{subsec:target-aware-attention}

The generator yields $C$ opposite-side representations, only part of which may be useful for a specific query or video. FiGen therefore uses target-aware attention to aggregate them according to the current-side semantic state. Taking the query tower as an example, $X_Q$ serves as the attention target, while generated video-side representations serve as keys and values after the stop-gradient operation: 
\begin{equation}
    \widetilde{E}_V
    =\sum_{c=1}^{C}
    \alpha_c\mathbf{v}_c,
    \qquad
    \alpha_c=
    \mathrm{softmax}_c\!\left(
    \frac{\mathbf{q}^{\top}\mathbf{k}_c}{\sqrt{d}}
    \right),
    \label{eq:target-attention}
\end{equation}
where $\mathbf{q}=W_QX_Q$, $\mathbf{k}_c=W_K\mathrm{sg}[\widehat{E}_V^{(c)}]$, and $\mathbf{v}_c=W_V\mathrm{sg}[\widehat{E}_V^{(c)}]$. The stop-gradient operator $\mathrm{sg}[\cdot]$ prevents main-task gradients from updating the generator through the generated representations.

The aggregated representation $\widetilde{E}_V$ is added to $X_Q$ via a residual connection and fed into the query-tower DNN~\cite{qu2016product} to obtain $E_Q$. The video tower applies the symmetric V2Q process. FiGen therefore injects Inter-Level and Intra-Level cross-side semantics before late interaction while preserving offline pre-computation.

\subsection{Model Optimization}
\label{subsec:model-optimization}

\paragraph{Generator Training Objective.}
\label{para:generator-training-objective}
The Q2V Generator is optimized via the posterior reconstruction path (Eq.~\eqref{eq:encoder-posterior} to Eq.~\eqref{eq:posterior-decoding}). Reconstruction and KL regularization are jointly applied to align posterior training with prior-based inference~\cite{sohn2015cvae}.

(1) {\it Reconstruction Loss.} 
% \label{para:reconstruction-loss}
The reconstruction term aligns each decoded representation with its target candidate video representation under the same Inter-Level condition: 
\begin{equation}
    \mathcal{L}_{\mathrm{rec}}^{\mathrm{Q2V}}(\mathcal{S})
    =\frac{1}{M d}\sum_{i=1}^{M}
    \left\|\widehat{E}_{V_i}-
    \mathrm{sg}\bigl[E_{V_i}\bigr]\right\|_2^2,
    \label{eq:reconstruction-loss}
\end{equation}
where $\mathrm{sg}[\cdot]$ isolates generator learning from the main-tower encoder.

(2) {\it KL Regularization.} 
% \label{para:kl-regularization}
The KL term regularizes the encoder distribution toward the standard Gaussian prior used in inference. With latent dimension $d_z$, it is computed as 
\begin{equation}
    \mathcal{L}_{\mathrm{KL}}^{\mathrm{Q2V}}(\mathcal{S})
    =\frac{1}{2M}
    \sum_{i=1}^{M}
    \sum_{j=1}^{d_z}
    \left(
    \mu_{i,j}^2+\sigma_{i,j}^2
    -\log\sigma_{i,j}^2-1
    \right).
    \label{eq:kl-loss}
\end{equation}

(3) {\it Generator Loss.} 
% \label{para:generator-loss}
To mitigate posterior collapse, we anneal the KL coefficient~\cite{fu2019cyclical} over training step $u$: 
\begin{equation}
    \beta(u)=\beta_{\max}
    \min\left(1,\frac{u}{T_{\mathrm{warm}}}\right),
    \label{eq:kl-annealing}
\end{equation}
and define the bidirectional generator loss as
\begin{equation}
    \mathcal{L}_{\mathrm{gen}}
    =\sum_{\delta\in\{\mathrm{Q2V},\mathrm{V2Q}\}}
    \left(
    \mathcal{L}_{\mathrm{rec}}^{\delta}
    +\beta(u)\mathcal{L}_{\mathrm{KL}}^{\delta}
    \right).
    \label{eq:generator-loss}
\end{equation}

\paragraph{Joint Objective and Gradient Isolation.}
\label{para:joint-objective}
The final objective integrates the primary task (as defined in Eq.~\eqref{eq:main-loss}) with the generator losses:
\begin{equation}
    \mathcal{L}
    =\mathcal{L}_{\mathrm{main}}
    +\lambda_{\mathrm{gen}}\mathcal{L}_{\mathrm{gen}}.
    \label{eq:joint-objective}
\end{equation}

\section{Experiments}

\subsection{Experimental Setup}

\noindent \textbf{Datasets.}
(1) \textit{Industrial LVS Dataset.} To evaluate FiGen in realistic short-video search, we build a private \textbf{L}arge-scale \textbf{V}ideo \textbf{S}earch (\textbf{LVS}) dataset using session logs from Kuaishou Search, a large-scale commercial short-video search platform. The dataset contains about 664 million training sessions and over 13 billion query--video pairs. Relevance levels ($\mathcal{R}=\{0,\ldots,5\}$) are derived from candidate sources and user feedback. A test set of 1 million sessions is independently constructed, each pairing the pre-ranking candidates with their final-ranking positions. 

(2) \textit{Public Benchmarks.} We test FiGen's generality on the following three public benchmarks: MovieLens-1M\footnote{\url{https://grouplens.org/datasets/movielens/}}, Amazon Electronics\footnote{\url{http://jmcauley.ucsd.edu/data/amazon/}\label{sharedfootnote}}, and Alibaba\footnote{\url{https://tianchi.aliyun.com/dataset/56}}. All datasets supervise a binary click head with $\mathcal{L}_{\mathrm{xtr}}$ (Eq.~\eqref{eq:xtr-loss}) under the same binary labels as the baselines, keeping AUC and Logloss comparable. To reproducibly validate Inter-Level generation, we map the 1--5 star ratings of MovieLens-1M to $R=5$ ordered levels via $r=s-1$ (where $s$ is the original star rating) and add the InfoNCE ranking loss (Eq.~\eqref{eq:infonce}), while Amazon and Alibaba remain binary ($R=2$). Following \citet{yang2025hit}, each dataset is split 80\%/20\% for training/testing. More details of both datasets are provided in the Appendix~\ref{app:datasets}.

\noindent \textbf{Metrics.}
On LVS, we report \textbf{AUC} (on the click target), \textbf{Recall@50}, and \textbf{MRR@50}: Recall@50 measures whether final-ranking top-10 strongly relevant videos are retrieved into the top-50 pre-ranking results, and MRR@50 further checks whether they rank near the top. On public benchmarks, we report \textbf{AUC}, \textbf{Logloss}, and \textbf{RelaImpr}, the relative AUC improvement over DSSM: 
\begin{equation}
    \mathrm{RelaImpr}
    =\left(
    \frac{\mathrm{AUC}(\mathrm{model})-0.5}
    {\mathrm{AUC}(\mathrm{base})-0.5}
    -1
    \right)\times100\%.
\end{equation}

\noindent \textbf{Implementation Details.}
All models are implemented in PyTorch and optimized with Adam~\cite{kingma2014adam}. We use embedding dimension 32 and $[300,300,32]$ tower MLPs. FiGen uses two-layer generator MLPs ($[64,32]$), latent dimension 8, and $\tau{=}0.07$. For Intra-Level generation, we set $K{=}4$ on public benchmarks and $K{=}3$ on LVS. MovieLens uses its native $R{=}5$ levels, while Amazon and Alibaba remain binary ($R{=}2$)More details are provided in the Appendix~\ref{app:implementation}.

\subsection{Experimental Results Compared to Baselines}

\begin{table*}[!htbp]
\centering
\resizebox{\textwidth}{!}{
\begin{tabular}{lcccccccccc}
\toprule
\multirow{2}{*}{Model} & \multirow{2}{*}{\#\,Params} &
  \multicolumn{3}{c}{Alibaba} & \multicolumn{3}{c}{MovieLens} & \multicolumn{3}{c}{Amazon} \\
\cmidrule(lr){3-5}\cmidrule(lr){6-8}\cmidrule(lr){9-11}
& & AUC\,$\uparrow$ & Logloss\,$\downarrow$ & RelaImpr\,$\uparrow$ & AUC\,$\uparrow$ & Logloss\,$\downarrow$ & RelaImpr\,$\uparrow$ & AUC\,$\uparrow$ & Logloss\,$\downarrow$ & RelaImpr\,$\uparrow$ \\
\midrule
DSSM \citep{huang2013dssm}          & 0.74M & 0.6579 & 0.2292 & 0\%     & 0.8697 & 0.4559 & 0\%     & 0.8469 & 0.4313 & 0\%     \\
DAT \citep{yu2021dual}                  & 0.76M & 0.6598 & 0.2279 & 1.20\%  & 0.8712 & 0.4556 & 0.40\%  & 0.8480 & 0.4278 & 0.32\%  \\
MVKE \citep{xu2022mixture}              & 0.84M & 0.6625 & 0.2276 & 2.91\%  & 0.8720 & 0.4511 & 0.62\%  & 0.8503 & 0.4324 & 0.98\%  \\
Poly-Encoder \citep{humeau2019poly}     & 0.87M & 0.6657 & 0.2273 & 4.94\%  & 0.8734 & 0.3971 & 1.00\%  & 0.8595 & 0.3855 & 3.63\%  \\
IntTower \citep{li2022inttower}         & 1.18M & 0.6827 & 0.2245 & 15.71\% & 0.8974 & 0.3128 & 7.49\%  & 0.8696 & 0.3309 & 6.54\%  \\
Wide\&Deep \citep{cheng2016wide}        & 0.68M & 0.6814 & 0.2250 & 14.88\% & 0.8820 & 0.3344 & 3.32\%  & 0.8615 & 0.3409 & 4.21\%  \\
DeepFM \citep{guo2017deepfm}            & 0.68M & 0.6820 & 0.2247 & 15.26\% & 0.8920 & 0.3211 & 6.03\%  & 0.8643 & 0.3405 & 5.02\%  \\
DCN \citep{wang2017deep}                & 0.68M & 0.6831 & 0.2244 & 15.96\% & 0.8964 & 0.3151 & 7.22\%  & 0.8665 & 0.3366 & 5.65\%  \\
AutoInt \citep{song2019autoint}         & 0.70M & 0.6867 & 0.2238 & 18.24\% & 0.8948 & 0.3192 & 6.79\%  & 0.8686 & 0.3351 & 6.26\%  \\
COLD \citep{wang2020cold}               & 0.68M & 0.6816 & 0.2248 & 15.01\% & 0.8836 & 0.3297 & 3.75\%  & 0.8633 & 0.3402 & 4.73\%  \\
HIT \citep{yang2025hit}                 & 0.79M & 0.7226 & 0.2104 & 40.98\% & 0.9048 & 0.3026 & 9.49\%  & 0.8784 & 0.3225 & 9.08\%  \\
\midrule
\textbf{FiGen} (ours)                   & 0.80M & \textbf{0.7308} & \textbf{0.2031} & \textbf{46.17\%} & \textbf{0.9182} & \textbf{0.2910} & \textbf{13.12\%} & \textbf{0.8821} & \textbf{0.3131} & \textbf{10.15\%} \\
\bottomrule
\end{tabular}}
\caption{Offline performance on public benchmarks. FiGen results are averaged over 10 independent runs. Baseline results are taken from the HIT~\citep{yang2025hit}. RelaImpr is computed relative to the vanilla two-tower DSSM baseline. The symbols $\uparrow$ and $\downarrow$ indicate that higher and lower values are better, respectively. }
\label{tab:main-results}
\end{table*}

\noindent \textbf{Baselines.}
We compare FiGen with representative pre-ranking methods on both the industrial LVS dataset and public benchmarks. On LVS, we include strong industrial baselines DSSM~\citep{huang2013dssm}, DAT~\citep{yu2021dual}, COLD~\citep{wang2020cold}, and HIT~\citep{yang2025hit}. On public datasets, DSSM serves as the vanilla two-tower baseline. DAT and MVKE~\citep{xu2022mixture} incorporate early cross-side interaction. Poly-Encoder~\citep{humeau2019poly} and IntTower~\citep{li2022inttower} enhance late interaction. Wide\&Deep~\citep{cheng2016wide}, DeepFM~\citep{guo2017deepfm}, DCN~\citep{wang2017deep}, AutoInt~\citep{song2019autoint}, COLD, and HIT capture high-order feature interactions.

\noindent \textbf{Industrial Multi-Level Validation.}
We first evaluate FiGen on the LVS dataset, where training instances contain ordered relevance levels and test targets are derived from final-ranking top-10 results. As shown in Table~\ref{tab:internal-validation}, FiGen consistently outperforms all competitive baselines across all metrics. It confirms that fine-grained generative alignment yields more accurate query–video matching in real industrial search scenarios.

\noindent \textbf{Public Benchmark Results.} 
The experiments are designed to demonstrate the scalability of the proposed method. Table~\ref{tab:main-results} presents the results on public benchmarks, where FiGen consistently achieves the best AUC and Logloss across all datasets. The gains over DAT and HIT verify the benefit of generating fine-grained opposite-side representations rather than fitting averaged targets, while those over high-order interaction models show that generative alignment is an effective and parameter-efficient interaction mechanism. Notably, FiGen's advantage is most pronounced on the multi-level MovieLens ($R{=}5$), where Inter-Level generation conditions on graded ratings, confirming that multi-level generation yields additional gains beyond the binary case.

\begin{table}[t]
\centering
\resizebox{\columnwidth}{!}{
\small
\begin{tabular}{lccc}
\toprule
Model & AUC\,$\uparrow$ & Recall@50\,$\uparrow$ & MRR@50\,$\uparrow$ \\
\midrule
DSSM~\cite{huang2013dssm} & 0.7618 & 0.6071 & 0.2846 \\
DAT~\cite{yu2021dual} & 0.7679 & 0.6189 & 0.2927 \\
COLD~\cite{wang2020cold} & 0.7712 & 0.6232 & 0.2979 \\
HIT~\cite{yang2025hit} & 0.7764 & 0.6334 & 0.3058 \\
\midrule
\textbf{FiGen} (ours) & \textbf{0.7867} & \textbf{0.6452} & \textbf{0.3172} \\
\bottomrule
\end{tabular}}
\caption{Results on the LVS test set. Recall@50 and MRR@50 use final-ranking top-10 videos as positives.}
\label{tab:internal-validation}
\end{table}

Overall, these results demonstrate the value of fine-grained generative alignment for both industrial and public pre-ranking scenarios: Inter-Level conditions distinguish matching intensities, while Intra-Level variations enrich generated semantics for retrieving strongly relevant videos.

\subsection{Ablation Study}

As shown in Table \ref{tab:ablation}, we ablate FiGen on Alibaba and LVS to examine the overall generation framework, Inter-Level generation, Intra-Level sampling, and target-aware aggregation. More ablation studies are provided in the Appendix~\ref{app:more-ablation}.

\noindent \textbf{Impact of the Generative Module.}
Panel~A evaluates the overall generation framework. Removing the generators reduces FiGen to the underlying two-tower backbone and causes the largest degradation on both Alibaba and LVS, confirming that generated opposite-side representations are the main source of improvement. Replacing prior sampling with deterministic mean decoding (w/o sampling) recovers part of the loss but remains inferior to FiGen, showing that Intra-Level sampling provides useful variations beyond a single mean representation.

\begin{table}[!htbp]
\centering
\resizebox{\columnwidth}{!}{
\begin{tabular}{lccccc}
\toprule
& \multicolumn{2}{c}{Alibaba} & \multicolumn{3}{c}{LVS} \\
\cmidrule(lr){2-3}\cmidrule(lr){4-6}
Model & AUC\,$\uparrow$ & Logloss\,$\downarrow$ & AUC\,$\uparrow$ & Recall@50\,$\uparrow$ & MRR@50\,$\uparrow$ \\
\midrule
\textbf{FiGen} & \textbf{0.7308} & \textbf{0.2031} & \textbf{0.7867} & \textbf{0.6452} & \textbf{0.3172} \\
\midrule
\multicolumn{6}{l}{\textit{Panel A: Ablation on the generative module}} \\
\midrule
w/o generators       & 0.7172 & 0.2145 & 0.7721 & 0.6241 & 0.3004 \\
w/o sampling         & 0.7247 & 0.2086 & 0.7812 & 0.6384 & 0.3128 \\
\midrule
\multicolumn{6}{l}{\textit{Panel B: Ablation on target-aware attention}} \\
\midrule
w/o TAtt (concat)   & 0.7277 & 0.2064 & 0.7841 & 0.6417 & 0.3151 \\
w/o TAtt (avg pool) & 0.7254 & 0.2083 & 0.7821 & 0.6395 & 0.3136 \\
\midrule
\multicolumn{6}{l}{\textit{Panel C: Ablation on Inter-Level generation}} \\
\midrule
w/o Inter-Level gen. & 0.7203 & 0.2118 & 0.7760 & 0.6329 & 0.3055 \\
binary-level gen.    & 0.7308 & 0.2031 & 0.7827 & 0.6403 & 0.3142 \\
positive-only gen.   & 0.7265 & 0.2072 & 0.7793 & 0.6356 & 0.3086 \\
\bottomrule
\end{tabular}}
\caption{Ablation study on Alibaba and the industrial LVS dataset. Each panel isolates one design component.}
\label{tab:ablation}
\end{table}
\noindent \textbf{Impact of Target-Aware Attention.} 
Panel~B examines target-aware aggregation. TAtt assigns adaptive weights by the current-side semantic state, while concatenation and average pooling combine semantics statically. Both static variants degrade performance, indicating that generated representations contribute unequally to each query--video match and should be selected adaptively.

\noindent \textbf{Impact of Inter-Level Generation.}
Panel~C evaluates whether FiGen needs relevance levels for Inter-Level generation. We consider three ablations: (i) removing level information, (ii) binarizing the LVS labels by mapping levels $0$--$2$ to negative and levels $3$--$5$ to positive, and (iii) using only the positive level after binarization for generation. FiGen consistently outperforms these variants, showing that fine-grained relevance levels are important for modeling different matching intensities.

\begin{figure}[t]
    \centering
    \includegraphics[width=1.0\linewidth]{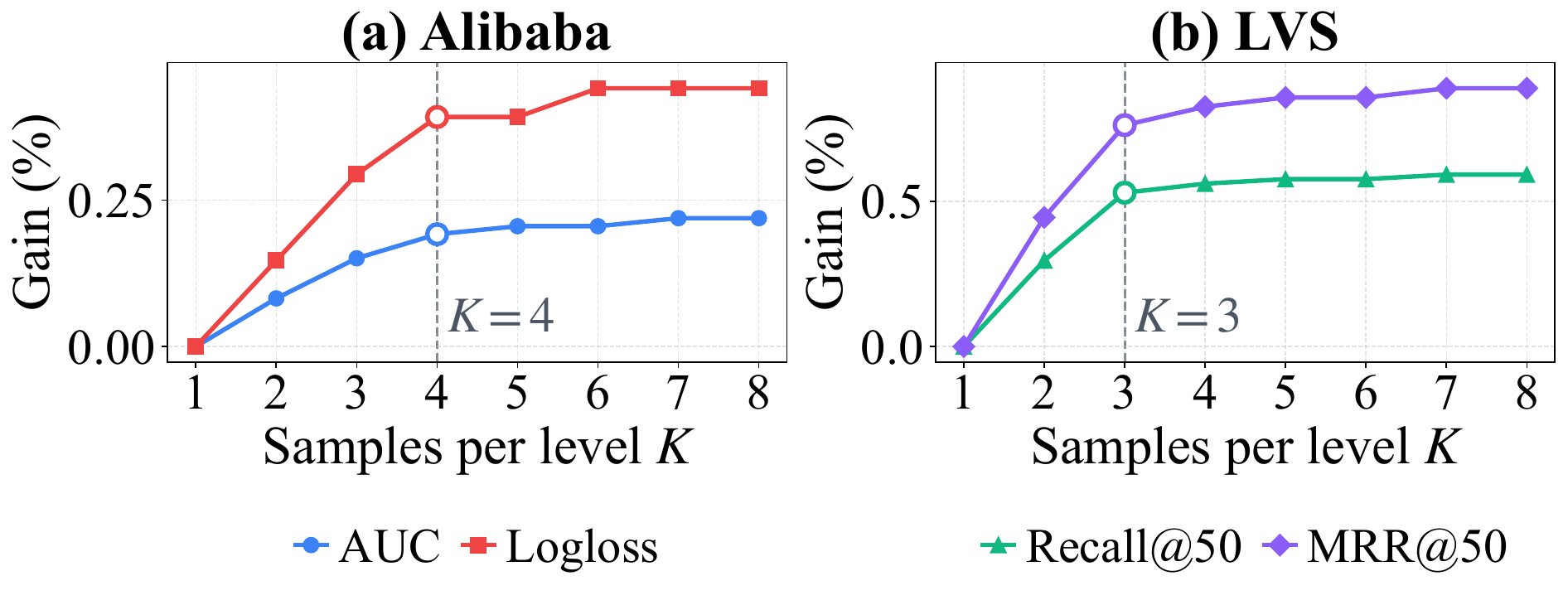}
    \caption{Sensitivity to $K$ (latent samples per level).}
    \label{fig:decoder-samples-sensitivity}
\end{figure}

\noindent \textbf{Impact of Intra-Level Samples.}
We vary the number $K$ of latent samples per relevance level from 1 to 8 to study Intra-Level sampling. Figure~\ref{fig:decoder-samples-sensitivity} reports normalized gains over the single-sample setting ($K{=}1$). For lower-is-better metrics such as Logloss, we plot the relative reduction, so that {\it higher values} indicate {\it better performance} for all metrics. The gains become stable after $K{=}4$ on Alibaba and $K{=}3$ on LVS, showing that a small number of prior latent samples is sufficient to capture useful Intra-Level variations.

\subsection{Mechanism Analysis of Fine-Grained Generation}
We analyze whether FiGen generates representations consistent with real relevance-level distributions, comparing original tower embeddings, deterministic mean representations, and FiGen representations decoded from the generator prior.

We first quantify the comparison over $1{,}000$ queries randomly sampled from the LVS test set using three metrics(definitions in the Appendix~\ref{app:mechanism-quant}): Maximum Mean Discrepancy (\textbf{MMD})~\citep{gretton2006kernel} between the prior-sampled representations $\widehat{E}_V^{(r,k)}$ and the original ones $E_{V_i}$ for distribution alignment, \textbf{Coverage} for Intra-Level diversity, and the \textbf{Silhouette} coefficient for Inter-Level separability. As reported in Table~\ref{tab:mechanism-quant}, FiGen achieves lower MMD and higher Coverage than mean decoding, showing that prior sampling recovers the multi-cluster structure that a single averaged representation collapses. Its Silhouette score is close to that of the original representations and higher than that of mean decoding, confirming that relevance-level conditions preserve Inter-Level discriminability.

\begin{table}[t]
\centering
\small
\begin{tabular}{lccc}
\toprule
Method & MMD\,$\downarrow$ & Coverage\,$\uparrow$ & Silhouette\,$\uparrow$ \\
\midrule
Original & --     & 1.000 & 0.607 \\
\midrule
Mean     & 0.352 & 0.214 & 0.549 \\
\textbf{FiGen} & \textbf{0.118} & \textbf{0.812} & \textbf{0.562} \\
\bottomrule
\end{tabular}
\caption{Quantitative mechanism analysis on the LVS test set over $1{,}000$ sampled queries, averaged across levels $r{=}0$--$3$. $\uparrow$/$\downarrow$ denotes higher/lower is better.}
\label{tab:mechanism-quant}
\end{table}

\begin{figure}[t]
\centering
\includegraphics[width=8.2cm]{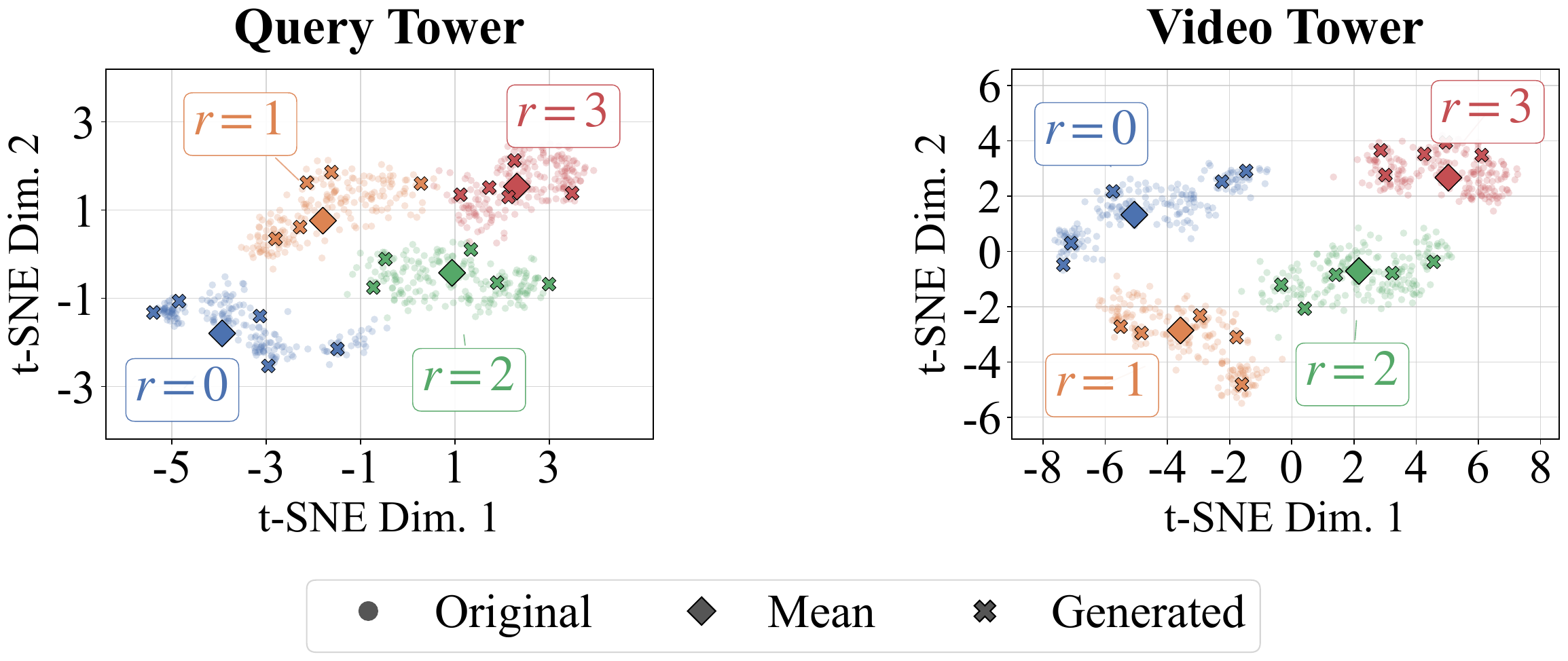}

\caption{Visualization of fine-grained representations for one randomly selected LVS case per tower. Circles denote original representations, diamonds denote mean representations, and crosses denote those generated from the prior. We use $K=5$ for this visualization.}

\label{fig:mechanism}
\end{figure}

To visualize these effects, we build one case per tower from the LVS test set: for the query tower we randomly pick a query and sample $200$ videos per level ($r=0$--$3$), and symmetrically pick a random video with $200$ queries for the video tower, then project their representations via t-SNE~\citep{van2008visualizing}. As shown in Figure~\ref{fig:mechanism}, original representations within the same level form several semantic clusters rather than concentrating around one center, reflecting that videos of the same matching intensity may still differ in intent, topic, or content style. Mean representations compress each level into a single point that often falls between clusters. In contrast, FiGen representations spread around the semantic clusters and cover fine-grained Intra-Level variations, while levels $r=0$--$3$ remain separated in both towers.

\subsection{Online Testing}
\label{sec:online_test}

We deploy FiGen in Kuaishou Search, running a 5-day A/A test followed by a 7-day A/B test on 20\% of search traffic split equally between the production baseline and FiGen, which adds only the generator and target-aware attention modules.

We report three user-satisfaction metrics and one serving-efficiency metric. \textit{Active query reformulation rate} (AQRR) is the fraction of requests in which users reformulate their query after viewing the results. A lower AQRR indicates better intent satisfaction. \textit{Video playback duration} (VPD) measures total video consumption time. \textit{Top-4 strongly relevant page-view ratio} (Top-4 SR-PVR) is the fraction of page views whose top-4 results contain at least one video with relevance score $\geq 0.75$. Query-tower inference latency is measured at 2,000 queries per second (QPS) on identical hardware.

\begin{table}[t]
\centering
\small
\setlength{\tabcolsep}{4pt}
\begin{tabular}{@{}lcc@{}}
\toprule
Metric & Change & 95\% CI \\
\midrule
AQRR $\downarrow$         & $-0.151\%$ & $[-0.39\%, -0.02\%]$ \\
VPD $\uparrow$            & $+0.232\%$ & $[0.03\%, 0.45\%]$   \\
Top-4 SR-PVR $\uparrow$   & $+0.143\%$ & $[0.10\%, 0.19\%]$   \\
\midrule
Query-tower inference latency $\downarrow$
  & \multicolumn{2}{c@{}}{$12.43\,\mathrm{ms} \rightarrow 12.60\,\mathrm{ms}$} \\
\bottomrule
\end{tabular}
\caption{Online A/B testing results against the production baseline. CI denotes the 95\% confidence interval. Query-tower inference latency is measured at 2,000 QPS on the query-side service.}
\label{tab:online_res}
\end{table}

\noindent \textbf{User Satisfaction.}
As shown in Table~\ref{tab:online_res}, the point estimates favor FiGen on all three satisfaction metrics. AQRR decreases by 0.151\%, indicating fewer query reformulations. VPD increases by 0.232\%, and Top-4 SR-PVR increases by 0.143\%, indicating stronger engagement and more strongly relevant videos in the top four positions, respectively.

\noindent \textbf{Serving Efficiency.}
Since video-side representations are pre-computed offline and query-side generation runs once per request, the increase in query-tower latency equals the increase in total online inference latency, which rises only marginally from 12.43 ms to 12.60 ms, preserving the low-latency requirement of industrial pre-ranking.

\section{Conclusion}
We proposed FiGen, a fine-grained generative alignment framework for pre-ranking in short-video search. Its bidirectional Q2V and V2Q generators capture Inter-Level relevance and Intra-Level variations, while target-aware attention aggregates representations efficiently. Experiments on benchmarks, the LVS dataset, and online A/B tests show FiGen improves ranking quality with minimal latency. Future work will explore more generative schemes.

\bibliography{aaai2027}

\newpage
\appendix

\lstset{
  language=Python,        % 设置语言
  basicstyle=\ttfamily\small,  % 基本字体样式
  numbers=left,           % 行号位置
  numberstyle=\tiny\color{gray}, % 行号样式
  keywordstyle=\color{blue},    % 关键字颜色
  commentstyle=\color{gray},   % 注释颜色
  stringstyle=\color{black},     % 字符串颜色
  breaklines=true,        % 自动换行
  frame=leftline,           % 加边框
  captionpos=b            % 标题位置
}

\appendix
\setcounter{secnumdepth}{2}
% Include this file after \appendix in the main document.
\newcommand{\figenlead}[1]{\par\addvspace{0.35\baselineskip}\noindent\emph{#1.}\enspace\ignorespaces}

\section{Dataset Details}
\label{app:datasets}

This section specifies the dataset construction protocol used in our
experiments. We first describe the industrial \textbf{L}arge-scale
\textbf{V}ideo \textbf{S}earch (\textbf{LVS}) dataset, which is collected
from production short-video search traffic, including its behavioral
feedback signals and the construction of its six ordered relevance
levels. We then summarize the public benchmarks and the preprocessing
protocol adopted for them.

\subsection{Industrial LVS Dataset}
\label{app:lvs}

To evaluate \textbf{Fi}ne-grained \textbf{Gen}eration (\textbf{FiGen})
under realistic short-video search traffic, we construct a private LVS
dataset by sampling search sessions from a production short-video search
platform. Each session corresponds to one search request and is
represented as
$\mathcal{S}=(x_q,\{(x_{v_i},r_i,\{y_{i,t}\}_{t\in\mathcal{T}})\}_{i=1}^{M})$,
where $x_q$ denotes the query and user context, $x_{v_i}$ denotes a
candidate video, $M$ is the number of candidates in the session,
$r_i\in\mathcal{R}=\{0,\ldots,5\}$ is the constructed relevance level,
and $\{y_{i,t}\}_{t\in\mathcal{T}}$ are behavioral labels over the
target set $\mathcal{T}$. The training split contains approximately
$664$ million sessions and more than $13$ billion query--video pairs.

\subsubsection{Behavioral Feedback Signals}
\label{app:lvs-behaviors}

For each exposed candidate video, we collect four types of user feedback
that jointly characterize different degrees of user satisfaction. These
signals define the behavior target set
$\mathcal{T}=\{\textit{long-view},\textit{click},\textit{like},\textit{follow}\}$
used to supervise the multi-target behavioral prediction head:
\begin{itemize}
    \item \textbf{Long-view.} A duration-aware playback signal that
    normalizes consumption by the physical length of a video. For videos
    with duration in $[3\text{s},18\text{s}]$, a \emph{long-view} is
    recorded when the video is \emph{watched to completion}; for videos
    longer than $18\text{s}$, it is recorded once the accumulated
    playback time \emph{reaches $18\text{s}$}. This definition avoids
    penalizing short videos while preventing very long videos from
    dominating the consumption signal, thereby providing a comparable
    measure of substantive viewing across video durations.
    \item \textbf{Click.} The user actively enters the video, indicating
    explicit query-triggered interest.
    \item \textbf{Like.} The user expresses positive affect toward the
    content, yielding a stronger but substantially sparser satisfaction
    signal.
    \item \textbf{Follow.} The user follows the video author, which is
    the strongest and rarest engagement signal and reflects sustained
    interest beyond the current request.
\end{itemize}
These behaviors differ substantially in both intensity and frequency, and
therefore provide complementary supervision. Long-view and click capture
broad consumption and intent, whereas like and follow capture high-value
but sparse satisfaction. We regard a candidate as behaviorally
\emph{interacted} if it triggers a long-view or any click/like/follow
action.

\subsubsection{Relevance-Level Construction}
\label{app:lvs-relevance}

Unlike public benchmarks that usually provide a single binary click
label, an industrial search session contains candidates produced by
multiple cascade stages (pre-ranking, final ranking, and exposure), whose
feedback signals have heterogeneous reliability. Reducing such data to a
single positive/negative split would discard the ordinal information
implicit in the cascade. Following CroPS~\citep{xie2026crops}, we thus
construct each relevance level $r_i\in\mathcal{R}=\{0,\ldots,5\}$ as a
fused signal that jointly reflects candidate origin and observed
consumption feedback, with larger values denoting stronger query--video
relevance. The resulting ordered relevance levels are summarized in
Table~\ref{tab.hla} and detailed below.

% In the document preamble:
% \usepackage{booktabs,tabularx,tikz}

\begin{table}[t]
\centering
\small
\renewcommand{\arraystretch}{1.1}
\begin{tabular}{@{}c|p{0.66\columnwidth}|c@{}}
\toprule
     & \textbf{Sample Types} & \textbf{Level} \\
\midrule
 \textbf{Positive} & Long-viewed or interacted videos  & 5 \\
 \multirow{4}{*}{%
    \begin{tikzpicture}[baseline=(current bounding box.center)]
        \draw[->, thick] (0.0,0.9) -- (0.0,-0.10);
    \end{tikzpicture}
}
                & Clicked in final ranking                & 4 \\
                & Exposed in final ranking                     & 3 \\
                &  Unexposed in final ranking (top $100$) & 2 \\
                & Unexposed in final ranking (beyond top $100$) & 1 \\
\textbf{Negative} & Filtered between pre-ranking and ranking & 0 \\
\bottomrule
\end{tabular}
\caption{Relevance-level construction for the LVS dataset. Each level
fuses candidate origin and user feedback; larger labels indicate
stronger query--video relevance.}
\label{tab.hla}
\end{table}

The six levels are defined as follows, in descending order of relevance.
Since a level may contain many candidate videos within a session, we
randomly sample \emph{at most six videos per level} to keep session
lengths balanced and computationally tractable:
\begin{itemize}
    \item \textbf{Level $5$ (strongest positive).} Videos that receive a
    long-view or trigger any high-order interaction (like or follow).
    These candidates are directly confirmed by explicit user feedback
    and constitute the most reliable positive signal.
    \item \textbf{Level $4$.} Videos that are \emph{clicked} on the
    final-ranking result page but do not reach the long-view or
    high-order interaction threshold. A click indicates query-triggered
    interest, but is weaker than confirmed consumption.
    \item \textbf{Level $3$.} Videos that are \emph{exposed} to the user
    in the final ranking but receive no click. Exposure indicates that
    the final ranker considered them sufficiently competitive for
    display, and therefore provides a moderate positive signal.
    \item \textbf{Level $2$.} Videos that enter final ranking but are
    \emph{not exposed} and are ranked within the \emph{top $100$}
    positions. They pass the pre-ranking--ranking cascade but fall below
    the exposure cutoff, corresponding to a weak positive signal.
    \item \textbf{Level $1$.} Videos that enter final ranking but are
    \emph{not exposed} and are ranked \emph{beyond the top $100$}
    positions, from which we draw a random sample. Their low positions
    indicate marginal relevance and form the weakest positive level.
    \item \textbf{Level $0$ (negative).} Videos that are \emph{filtered
    out} between the pre-ranking and ranking stages, i.e., candidates
    forwarded by the pre-ranker but discarded by the downstream ranker.
    They act as hard negatives because they were competitive at recall
    time but judged irrelevant by the subsequent ranking stage.
\end{itemize}

This hierarchy converts each session from a binary set into an ordered
preference structure. The session-wise information noise-contrastive
estimation (InfoNCE) ranking loss, a contrastive objective that separates
higher-relevance candidates from lower-relevance ones within the same
session, can therefore preserve graded preferences by encouraging higher-level candidates to be ranked above lower-level ones,
while the long-view/click/like/follow labels simultaneously supervise the
multi-target prediction head.
Consequently, LVS provides the multi-level supervision
($\mathcal{R}=\{0,\ldots,5\}$) required to evaluate both Inter-Level and
Intra-Level generation.

\subsubsection{Test Set Construction}
\label{app:lvs-testset}

We independently construct a test set of $1$ million sessions to evaluate
pre-ranking quality with respect to downstream final-ranking outcomes.
For each session, the full set of pre-ranking candidates is used as the
retrieval pool and aligned with their final-ranking positions. We treat
the \emph{final-ranking top-$10$} videos as strongly relevant positives
that the pre-ranker should promote. This protocol enables Recall@$50$,
the fraction of target videos retrieved into the top-$50$ pre-ranking
results, and mean reciprocal rank
(MRR)@$50$, which emphasizes how high the first retrieved target video is
ranked within the top-$50$, to quantify whether the pre-ranker retrieves
these final-ranking top-$10$ videos into its own top-$50$ results and
ranks them near the top.

\subsection{Public Benchmarks}
\label{app:public}

To assess the generality of FiGen beyond the industrial scenario, we also
conduct experiments on three widely used public benchmarks. Their basic
statistics are reported in Table~\ref{table:statistics of datasets}.

\begin{table}[!htbp]
\centering
{\footnotesize
\begin{tabular}{ccccccc}
\toprule
Dataset & Users & Items & Samples \\
\midrule
MovieLens-1M & 6,040 & 3,952 & 1,000,000 \\
Amazon(Electro) & 192,403 & 630,01 & 1,689,188 \\
Alibaba & 1,061,768 & 785,597 & 26,557,961 \\
% Tencent(Online) &  1,000M+   & 10M+ & 3,600M+ \\
\bottomrule
\end{tabular}
\caption{Basic statistics of each dataset.}
\label{table:statistics of datasets}}
\end{table}

\begin{itemize}
    \item \textbf{MovieLens-1M} is a movie recommendation benchmark
    containing approximately $1$ million ratings from $6{,}040$ users on
    $3{,}952$ movies, with each interaction annotated by an explicit
    $1$--$5$ star rating. This graded feedback is well suited for
    evaluating Inter-Level generation. We map the $1$--$5$ stars to
    $R{=}5$ ordered relevance levels via $r{=}s-1$, yielding
    $\mathcal{R}=\{0,\ldots,4\}$ and preserving the ordinal structure of
    the original ratings. We additionally derive a binary click label so
    that area under the receiver operating characteristic curve (AUC),
    which measures ranking discrimination between positive and negative
    samples, and Logloss, which measures probabilistic calibration, remain
    directly comparable with prior baselines.
    \item \textbf{Amazon (Electronics)} is a subset of the Amazon review
    corpus in the Electronics category, consisting of approximately
    $1.69$ million review interactions from $192{,}403$ users.
    Following \citet{yang2025hit}, we convert explicit ratings into
    binary labels by treating ratings of $4$ or $5$ stars as positive
    feedback and ratings of $1$--$3$ stars as negative feedback,
    yielding a binary prediction task ($R{=}2$).
    \item \textbf{Alibaba} is a large-scale e-commerce click-through
    dataset collected from the Alibaba display advertising platform,
    containing approximately $26.56$ million user--item interactions over
    $1{,}061{,}768$ users and $785{,}597$ items. Clicks are used as
    positive labels, yielding a binary prediction task ($R{=}2$).
\end{itemize}

\figenlead{Preprocessing and splits}
For all public datasets, categorical features (e.g., user, item,
and context identifiers) are mapped into embedding tables of
dimension $32$, consistent with the implementation in the main
paper. Following \citet{yang2025hit}, we randomly split each
dataset into training and test sets with an $80\%/20\%$ ratio.
On all three benchmarks, we supervise a binary prediction head
using the same label construction protocol as the baselines
to ensure comparability in terms of AUC and Logloss.
On MovieLens-1M, we additionally apply the session-wise InfoNCE
ranking loss over the $R{=}5$ derived relevance levels to
evaluate the effectiveness of Inter-Level generation, whereas
Amazon and Alibaba remain binary tasks ($R{=}2$).

\section{Implementation Details}
\label{app:implementation}

This section complements the \emph{Implementation Details} paragraph in
the main paper by providing the full model configuration, generator
architecture, optimization setup, and serving protocol. These details are
intended to support reproducibility. All models are implemented in
PyTorch and optimized with Adam, an adaptive first-order gradient
optimizer~\citep{kingma2014adam}.

\subsection{Backbone and Feature Encoding}
\label{app:impl-backbone}

FiGen retains the standard decoupled two-tower backbone. All categorical
features, including query terms, user profiles, video identifiers (IDs),
authors, and context identifiers, are mapped into embedding tables of
dimension $32$.
The concatenated query-side and video-side features form the raw tower
inputs $X_Q$ and $X_{V}$, respectively. Each tower is a deep neural
network (DNN)~\citep{qu2016product} with hidden sizes $[300,300,32]$ and
rectified linear unit (ReLU) activations, producing a $32$-dimensional
output representation
($d{=}32$) for late interaction. The same backbone is used by 
baselines~\cite{yang2025hit} to ensure a fair comparison; FiGen differs only by introducing
the bidirectional generators and the target-aware attention module.

\subsection{Prediction Head}
\label{app:impl-head}

The late-interaction prediction head differs between the offline and
online settings. In both cases, FiGen adopts exactly the same head as the
corresponding baseline, so that the comparison isolates the effect of the
generative-alignment component.
\begin{itemize}
    \item \textbf{Offline experiments.} Following HIT~\citep{yang2025hit},
    an interaction-enhanced two-tower baseline, the two towers interact
    through an inner product between $E_Q$ and
    $E_V$. The resulting score is supervised by the binary click
    objective, together with the session-wise InfoNCE ranking loss when
    graded relevance levels are available. This single-score interaction
    is sufficient for the public benchmarks, which provide only one
    prediction target.
    \item \textbf{Online test.} On the industrial platform, we reuse the
    production baseline head, a multi-gate mixture-of-experts
    (MMoE)~\citep{ma2018modeling} architecture that performs multi-task
    prediction over
    $\mathcal{T}=\{\textit{long-view},\textit{click},\textit{like},
    \textit{follow}\}$. At inference time, the per-target scores are
    summed into a single ranking score, exactly as in the online
    baseline. Hence, the deployed model remains a drop-in replacement for
    the production pre-ranker, and the online comparison specifically
    measures the contribution of generative alignment.
\end{itemize}

\subsection{Bidirectional CVAE Generators}
\label{app:impl-generator}

FiGen augments the backbone with two symmetric conditional variational
autoencoders (CVAE): a query-to-video (Q2V) generator and a
video-to-query (V2Q) generator. We describe the Q2V direction below; the
V2Q direction is identical with the query and video roles exchanged.
\begin{itemize}
    \item \textbf{Level embeddings.} Each relevance level
    $r\in\mathcal{R}$ is associated with a learnable embedding
    $L_r\in\mathbb{R}^{d_l}$, where $d_l{=}8$. These embeddings provide
    the sole Inter-Level condition and are shared by the encoder and the
    decoder.
    \item \textbf{Encoder $\mathcal{E}_\theta$.} The encoder is a
    two-layer multi-layer perceptron (MLP) with hidden sizes $[64,32]$. It
    takes the concatenation
    $[X_Q;E_{V_i};L_{r_i}]$ as input and outputs the posterior mean
    $\boldsymbol{\mu}_i$ and log-variance
    $\log\boldsymbol{\sigma}_i^2$, each with latent dimension
    $d_z{=}8$. The latent code is sampled via the reparameterization
    $z_i=\boldsymbol{\mu}_i+\boldsymbol{\sigma}_i\odot
    \boldsymbol{\epsilon}_i$.
    \item \textbf{Decoder $\mathcal{D}_\theta$.} The decoder is a
    two-layer MLP with hidden sizes $[64,32]$. It maps $z_i$ together
    with $[X_Q;L_{r_i}]$ to the reconstructed $32$-dimensional video
    representation $\widehat{E}_{V_i}$.
\end{itemize}

\figenlead{Generation grid}
At inference time, the decoder is frozen and the true candidate
representation $E_{V_i}$ is unavailable. FiGen enumerates all level
embeddings $L_r$ ($R$ levels, corresponding to the Inter-Level axis) and,
for each level, draws $K$ latent codes
$z_{r,k}\sim\mathcal{N}(\mathbf{0},\mathbf{I})$ from the Gaussian prior
(corresponding to the Intra-Level axis). This produces an $R\times K$
generation grid, which is flattened into $C{=}R\times K$ generated
representations $\{\widehat{E}_V^{(c)}\}_{c=1}^{C}$, as in the
prior-decoding step of the main paper. Following the main-paper setting,
we use $K{=}4$ on the public benchmarks and $K{=}3$ on LVS. The number of
relevance levels is $R{=}6$ for LVS, $R{=}5$ for MovieLens-1M, and
$R{=}2$ for Amazon and Alibaba.

\subsection{Target-Aware Attention}
\label{app:impl-attention}

The $C$ generated opposite-side representations are aggregated by a
single-head target-aware attention module, as defined in the main paper.
The current-side state (e.g., $X_Q$ for the query tower) serves as the
query, while the generated representations, detached by stop-gradient
$\mathrm{sg}[\cdot]$, serve as keys and values. The projections
$W_Q,W_K,W_V$ map representations to dimension $d{=}32$, and the
attention logits are scaled by $1/\sqrt{d}$. The aggregated vector
$\widetilde{E}_V$ is added to $X_Q$ through a residual connection before
being fed into the tower DNN. In this way, Inter-Level and Intra-Level
cross-side semantics are injected \emph{before} late interaction, while
the two towers remain independently pre-computable.

\subsection{Training Objective and Optimization}
\label{app:impl-optimization}

The generator is trained through the posterior reconstruction path using
a squared-error reconstruction loss $\mathcal{L}_{\mathrm{rec}}$ and a
Kullback--Leibler (KL) regularizer $\mathcal{L}_{\mathrm{KL}}$ toward the
standard Gaussian prior, as defined in the main paper. To alleviate
posterior collapse, the
KL coefficient is linearly annealed as
$\beta(u)=\beta_{\max}\min(1,u/T_{\mathrm{warm}})$, with
$\beta_{\max}{=}0.1$ and $T_{\mathrm{warm}}{=}3000$ steps. The bidirectional
generator loss sums the Q2V and V2Q terms, and the final objective
combines the main task loss with the generator loss:
$\mathcal{L}=\mathcal{L}_{\mathrm{main}}
+\lambda_{\mathrm{gen}}\mathcal{L}_{\mathrm{gen}}$, where
$\lambda_{\mathrm{gen}}{=}1$. The softmax
temperature of the session-wise contrastive loss is set to $\tau{=}0.07$.
All models are trained with Adam using a learning rate of $0.001$ and a
batch size of $256$. We enforce gradient isolation with two stop-gradient
operators: one detaches the tower representation used as the
reconstruction target so that the generator does not distort the
backbone, and the other detaches the generated grid from the main-task
gradients so that the primary loss does not directly update the
generator.

\subsection{Deterministic Serving}
\label{app:impl-serving}
\figenlead{Motivation}
Intra-Level generation relies on random latent codes
$z_{r,k}\sim\mathcal{N}(\mathbf{0},\mathbf{I})$ drawn from the Gaussian
prior. If fresh random codes were sampled on every request, the same
query could produce different generated grids across repeated serving
calls. Such stochasticity is undesirable in production because it causes
pre-ranking scores for identical requests to fluctuate, weakens caching
and reproducibility, and complicates debugging and online monitoring.

\figenlead{Hash-seeded sampling}
We remove this serving-time randomness while preserving sample diversity.
The key observation is that the generated grid depends only on the
query-side input $X_Q$, because the true relevance level is not provided
to the towers at inference time. We therefore compute a hash of $X_Q$ and
use it as the random seed; from this seed, we draw the entire sequence of
$R\times K$ latent codes for the request. As a result, the same $X_Q$
always produces the same latent codes and hence the same generated grid,
whereas different queries obtain different seeds and thus different but
individually stable samples. The sampling procedure is therefore random
\emph{across} queries but deterministic \emph{within} each query.

\figenlead{Train--inference consistency}
Both training and inference use the same hash-of-$X_Q$ seeding scheme.
Thus, whenever a query appears during training and online serving, it
observes the same generation grid. This reduces the train--serving gap:
the towers are optimized on the same type of generated representations
that they consume at inference time. Throughout this process, the frozen
decoder is detached by stop-gradient, ensuring that consuming the grid
neither back-propagates into nor perturbs the generator.

\section{Additional Ablation Studies}
\label{app:more-ablation}

This section extends the ablation study in the main paper with a more
fine-grained analysis of FiGen's design choices. We discuss the
complementarity of its components, analyze sensitivity to key
generator-related hyper-parameters, and disentangle the effects of
training-time and inference-time sample numbers.

\subsection{Generator Hyperparameter Sensitivity}
\label{app:generator-hyperparameter-ablation}

We further investigate the sensitivity of FiGen to four generator
settings: the KL-annealing upper bound $\beta_{\max}$, the use of KL
warm-up, the latent dimension $d_z$, and the generation loss weight
$\lambda_{\mathrm{gen}}$. Unless otherwise stated, each experiment
changes only one factor while keeping the default configuration fixed
($\beta_{\max}{=}0.1$, KL warm-up enabled, $d_z{=}8$, and
$\lambda_{\mathrm{gen}}{=}1$). As shown in
Table~\ref{tab:app-hyper-sensitivity}, FiGen is robust to moderate
perturbations around the default configuration. In particular,
$\lambda_{\mathrm{gen}}$ exhibits near-uniform performance across a
two-order-of-magnitude range, demonstrating strong insensitivity.
Nevertheless, insufficient or excessive KL regularization, removing the
warm-up schedule, and under- or over-parameterizing the latent space all
lead to consistent performance degradation.

\begin{table}[t]
\centering
\resizebox{\columnwidth}{!}{
\small
\begin{tabular}{llccccc}
\toprule
\multirow{2}{*}{Hyper-parameter} & \multirow{2}{*}{Value} &
\multicolumn{2}{c}{Alibaba} & \multicolumn{3}{c}{LVS} \\
\cmidrule(lr){3-4}\cmidrule(lr){5-7}
& & AUC\,$\uparrow$ & Logloss\,$\downarrow$ & AUC\,$\uparrow$ & Recall@50\,$\uparrow$ & MRR@50\,$\uparrow$ \\
\midrule
\multirow{4}{*}{$\beta_{\max}$}
& 0.01 & 0.7276 & 0.2062 & 0.7830 & 0.6404 & 0.3129 \\
& 0.05 & 0.7295 & 0.2041 & 0.7856 & 0.6431 & 0.3164 \\
& \textbf{0.10} & \textbf{0.7308} & \textbf{0.2031} & \textbf{0.7867} & \textbf{0.6452} & \textbf{0.3172} \\
& 0.20 & 0.7288 & 0.2047 & 0.7849 & 0.6420 & 0.3156 \\
\midrule
KL warm-up
& w/o warm-up & 0.7278 & 0.2064 & 0.7832 & 0.6405 & 0.3130 \\
\midrule
\multirow{3}{*}{$d_z$}
& 4  & 0.7285 & 0.2050 & 0.7844 & 0.6421 & 0.3152 \\
& \textbf{8}  & \textbf{0.7308} & \textbf{0.2031} & \textbf{0.7867} & \textbf{0.6452} & \textbf{0.3172} \\
& 16 & 0.7299 & 0.2038 & 0.7858 & 0.6438 & 0.3161 \\
\midrule
\multirow{4}{*}{$\lambda_{\mathrm{gen}}$}
& 0.1  & 0.7299 & 0.2039 & 0.7858 & 0.6441 & 0.3162 \\
& \textbf{1}   & \textbf{0.7308} & \textbf{0.2031} & \textbf{0.7867} & \textbf{0.6452} & \textbf{0.3172} \\
& 5   & 0.7302 & 0.2036 & 0.7861 & 0.6445 & 0.3166 \\
& 10  & 0.7298 & 0.2041 & 0.7856 & 0.6438 & 0.3159 \\
\bottomrule
\end{tabular}}
\caption{Sensitivity to generator hyper-parameters ($\beta_{\max}$, KL warm-up, $d_z$, and $\lambda_{\mathrm{gen}}$). Best results are highlighted in bold.}
\label{tab:app-hyper-sensitivity}
\end{table}

\figenlead{KL regularization and warm-up}
The coefficient $\beta(u)=\beta_{\max}\min(1,u/T_{\mathrm{warm}})$
controls the strength of KL regularization in the CVAE generator.
Table~\ref{tab:app-hyper-sensitivity} exhibits a clear middle-optimum
pattern. When $\beta_{\max}{=}0.01$, the KL constraint is too weak to
align the posterior latent space with the standard Gaussian prior used at
inference time; consequently, Alibaba AUC drops from $0.7308$ to
$0.7276$, and LVS Recall@50 drops from $0.6452$ to $0.6404$. Increasing
$\beta_{\max}$ to $0.05$ recovers most of the performance loss,
indicating the benefit of moderate prior alignment. The best performance
is obtained at $\beta_{\max}{=}0.1$ across all metrics. Further increasing
$\beta_{\max}$ to $0.2$ slightly degrades performance, suggesting that
excessive KL pressure over-regularizes the posterior and weakens
instance-specific generation. We also remove the warm-up factor by
setting $\min(1,u/T_{\mathrm{warm}})$ to $1$ from the beginning of
training. This variant behaves similarly to the under-regularized case,
with Alibaba AUC decreasing to $0.7278$ and LVS Recall@50 decreasing to
$0.6405$. This result suggests that imposing full KL pressure before the
reconstruction path is sufficiently learned destabilizes generator
optimization. Overall, the default annealed setting provides a favorable
balance among reconstruction fidelity, posterior regularization, and
inference-time compatibility with prior sampling.

\figenlead{Latent dimension $d_z$}
The latent dimension determines the capacity available for modeling
Intra-Level variation. The results indicate that a compact yet expressive
latent space is preferable. With $d_z{=}4$, the generator has limited
capacity to represent fine-grained query--video variations within the
same relevance level, leading to lower Alibaba AUC ($0.7285$) and LVS
Recall@50 ($0.6421$). Increasing the dimension to the default
$d_z{=}8$ yields the best results on both datasets. A larger latent space
($d_z{=}16$) remains competitive but is slightly inferior, suggesting that
additional capacity does not necessarily yield better prior samples and
may make the latent distribution more difficult to regularize. We
therefore use $d_z{=}8$ as a stable bottleneck that captures Intra-Level
diversity without introducing unnecessary sampling noise.

\figenlead{Generation loss weight $\lambda_{\mathrm{gen}}$}
The scalar $\lambda_{\mathrm{gen}}$ balances the generative objective
$\mathcal{L}_{\mathrm{gen}}$ against the main ranking loss
$\mathcal{L}_{\mathrm{main}}$ in the overall training objective.
As shown in Table~\ref{tab:app-hyper-sensitivity}, varying
$\lambda_{\mathrm{gen}}$ across a two-order-of-magnitude range
($0.1$ to $10$) causes only marginal fluctuations: Alibaba AUC changes
by at most $0.0010$ and LVS Recall@50 by at most $0.0014$, with
$\lambda_{\mathrm{gen}}{=}1$ being marginally the best on all metrics.
This insensitivity can be attributed to the disjoint parameter coupling
between the two losses: $\mathcal{L}_{\mathrm{gen}}$ exclusively updates
the VAE module (encoder, decoder, and latent projections), whereas
$\mathcal{L}_{\mathrm{main}}$ exclusively updates the query tower and
video tower. Because the two loss terms optimize entirely separate
parameter sets, their relative weighting does not create conflicting
gradients and therefore has little effect on the ranking performance. We
use $\lambda_{\mathrm{gen}}{=}1$ as the default, which requires no
manual tuning in practice.

\subsection{Training and Inference Sample Counts}
\label{app:train-inference-k-ablation}

A matched-setting experiment can vary the number $K$ of latent samples
per relevance level during both training and inference, showing that
performance tends to saturate after a small number of samples. However,
this protocol requires training a separate model for every $K$ and does
not address a practical deployment question: once a generator has been
trained with a fixed $K$, can the number of prior samples be changed only
at inference time?

To answer this question, we conduct an additional experiment that fixes
the training configuration and sweeps only the inference-time sample
number. Specifically, we train FiGen with the default
$K_{\mathrm{train}}{=}4$ on Alibaba and $K_{\mathrm{train}}{=}3$ on LVS,
and then evaluate the same trained model with
$K_{\mathrm{infer}}\in\{1,2,3,4,6,8\}$ prior samples per level. This
protocol isolates the flexibility of the learned generator: because the
decoder maps any independently sampled latent code
$z\sim\mathcal{N}(\mathbf{0},\mathbf{I})$ under a level condition, it
should naturally support a variable number of inference-time samples.

\begin{table}[t]
\centering
\resizebox{\columnwidth}{!}{
\small
\begin{tabular}{lcccccc}
\toprule
\multirow{2}{*}{Dataset / metric} & \multicolumn{6}{c}{$K_{\mathrm{infer}}$ with fixed $K_{\mathrm{train}}$} \\
\cmidrule(lr){2-7}
& 1 & 2 & 3 & 4 & 6 & 8 \\
\midrule
Alibaba AUC ($K_{\mathrm{train}}{=}4$)     & 0.7252 & 0.7267 & 0.7282 & 0.7308 & 0.7310 & \textbf{0.7311} \\
Alibaba Logloss ($K_{\mathrm{train}}{=}4$) & 0.2085 & 0.2075 & 0.2050 & 0.2031 & 0.2030 & \textbf{0.2029} \\

LVS AUC ($K_{\mathrm{train}}{=}3$)       & 0.7838 & 0.7854 & 0.7867 & 0.7867 & 0.7868 & \textbf{0.7869} \\
LVS Recall@50 ($K_{\mathrm{train}}{=}3$) & 0.6414 & 0.6432 & 0.6452 & 0.6453 & 0.6454 & \textbf{0.6455} \\
LVS MRR@50 ($K_{\mathrm{train}}{=}3$)    & 0.3146 & 0.3158 & 0.3172 & 0.3173 & 0.3173 & \textbf{0.3174} \\
\bottomrule
\end{tabular}}
\caption{Inference-time sample-number sensitivity with the training-time sample number fixed. Best results are highlighted in bold.}
\label{tab:app-infer-k-sensitivity}
\end{table}

This fixed-training sweep complements the matched-setting analysis of the
sample number. Table~\ref{tab:app-infer-k-sensitivity} shows that
increasing $K_{\mathrm{infer}}$ consistently improves performance, but
the marginal gain becomes small once the inference-time sample number
reaches the training-time value. On Alibaba, increasing
$K_{\mathrm{infer}}$ from $1$ to $4$ improves AUC from $0.7252$ to
$0.7308$ and reduces Logloss from $0.2085$ to $0.2031$, whereas further
increasing $K_{\mathrm{infer}}$ to $8$ yields only marginal additional
gains. LVS exhibits the same trend: most of the improvement is obtained
before $K_{\mathrm{infer}}{=}3$, and the gains from $3$ to $8$ are very
small across AUC, Recall@50, and MRR@50. These results indicate that the
learned decoder supports flexible prior sampling at inference time, while
a small number of samples is already sufficient for effective
target-aware aggregation. In practice, this provides a controllable
latency--accuracy trade-off: larger $K_{\mathrm{infer}}$ can yield slight
additional improvements, but the default training-time values capture the
majority of the benefit with lower serving cost.

\section{Mechanism Analysis}
\label{app:mechanism-quant}

This section details the evaluation protocol and metric definitions used
in the quantitative mechanism analysis. Beyond the qualitative
t-distributed stochastic neighbor embedding (t-SNE) visualization, which
projects high-dimensional representations into two dimensions for visual
inspection, the analysis aims to verify whether FiGen produces
fine-grained representations whose distribution is consistent with the
real representation distribution at each relevance level.

\subsection{Evaluation Protocol}
\label{app:mechanism-protocol}

\figenlead{Query sampling}
We randomly sample $N=1{,}000$ queries from the LVS test set.
For the mechanism analysis, we consider four relevance
levels $\mathcal{R}_{\mathrm{eval}}=\{0,1,2,3\}$.
For each query $q$ and relevance level
$r\in\mathcal{R}_{\mathrm{eval}}$, we collect three
groups of $d$-dimensional representations:
\begin{itemize}
    \item \textbf{Original set} $\mathcal{O}_r^{q}=\{o_1,\dots,o_{n_r}\}$:
    the real candidate video representations $E_{V_i}$ whose relevance
    level equals $r$.
    \item \textbf{Mean point} $m_r^{q}=\mathcal{D}_\theta(\mathbf{0},[X_Q;L_r])$:
    the deterministic representation decoded at the prior mean
    $z=\mathbf{0}$. This setting disables Intra-Level prior sampling and
    therefore yields one representative point for each level.
    \item \textbf{FiGen set} $\mathcal{G}_r^{q}=\{g_{r,1},\dots,g_{r,K}\}$:
    the $K$ level-$r$ representations
    $g_{r,k}=\widehat{E}_{V}^{(r,k)}=\mathcal{D}_{\theta}(z_{r,k},[X_Q;L_r])$
    decoded by the frozen decoder $\mathcal{D}_\theta$ with
    $z_{r,k}\sim\mathcal{N}(\mathbf{0},\mathbf{I})$. 
    The full generation grid contains $R\times K$
    representations, where $R=6$ for LVS.
    For the quantitative mechanism analysis, we evaluate
    the generated representations corresponding to
    $r\in\mathcal{R}_{\mathrm{eval}}$.
\end{itemize}

\figenlead{Representation space and aggregation}
All metrics are computed in the \emph{original $d$-dimensional
representation space}, rather than in the two-dimensional t-SNE space.
t-SNE is used only for visualization because its nonlinear projection can
distort pairwise distances. For each query, we compute MMD and Coverage separately
for each relevance level in $\mathcal{R}_{\mathrm{eval}}=\{0,1,2,3\}$
and average the results across these levels. The Silhouette coefficient is computed jointly across the evaluated relevance levels for each query. We finally report the average results across the $N$ sampled queries.

\figenlead{Method comparison}
Each metric is evaluated by treating one of the three groups above as the
candidate representation set to be compared with the real set for the
same query and relevance level. FiGen uses $\mathcal{G}_r^{q}$, while the
Mean baseline replicates $m_r^{q}$ into $K$ identical points so that it
has the same sample count as FiGen.

\subsection{Metric Definitions}
\label{app:mechanism-metrics}

\subsubsection{Maximum Mean Discrepancy}
\label{app:metric-mmd}
Maximum Mean Discrepancy (MMD) evaluates whether the
real and generated point clouds are well aligned in the representation
space. Intuitively, a small MMD indicates that the generated points are
well mixed with the real points rather than forming a clearly separated
cloud; in this case, the generated representations behave like samples
from the real relevance-level distribution. Formally,
MMD~\citep{gretton2006kernel} measures the discrepancy between the generated
set $\mathcal{G}_r$ and the real set $\mathcal{O}_r$. We use a Gaussian
kernel:
\begin{equation}
    k(x,y)=\exp\!\left(-\frac{\|x-y\|_2^2}{2h^2}\right).
    \label{eq:app-gaussian-kernel}
\end{equation}
This kernel assigns a large value when two points are close, and the
unbiased empirical estimate is
\begin{equation}
\begin{aligned}
    \mathrm{MMD}^2(\mathcal{O}_r,\mathcal{G}_r)
    =&\;\frac{1}{n(n-1)}\sum_{i\neq j}k(o_i,o_j)\\
    &+\frac{1}{K(K-1)}\sum_{i\neq j}k(g_{r,i},g_{r,j})\\
    &-\frac{2}{nK}\sum_{i=1}^{n}\sum_{j=1}^{K}k(o_i,g_{r,j}).
\end{aligned}
    \label{eq:app-mmd}
\end{equation}
The first two terms characterize the within-set similarity of the real
and generated samples, respectively, whereas the cross term measures the
similarity between the two sets. When the generated samples interleave
with the real samples, the cross-set similarity increases and drives MMD
down. Since the three terms are normalized by $n(n-1)$, $K(K-1)$, and
$nK$, respectively, MMD compares the two \emph{distributions} without
requiring one-to-one correspondence; consequently, a small generated set
($K$ samples) can still be compared with a much larger real set
($n=n_r$ candidates).

\figenlead{Implementation} Following common
practice~\citep{gretton2012kernel,garreau2017large}, the bandwidth $h$ is set by
the median heuristic, i.e., the median of all pairwise Euclidean
distances within $\mathcal{O}_r\cup\mathcal{G}_r$. We report
\begin{equation}
    \mathrm{MMD}=\sqrt{\max(0,\mathrm{MMD}^2)}.
    \label{eq:app-mmd-report}
\end{equation}

\subsubsection{Cluster Coverage}
\label{app:metric-coverage}
Within a single relevance level, real videos are
not identical; they often form multiple semantic clusters, such as
different topics or content styles~\citep{xie2026crops}. Inspired by the
coverage metric commonly used to evaluate whether generated point sets
cover the support of real point clouds~\citep{achlioptas2018learning},
we define Coverage to quantify how many real semantic clusters are hit by
the generated samples. For a fixed query $q$ and relevance level $r$, a
cluster $j$ is considered \emph{covered} if at least one generated point
$g_{r,k}\in\mathcal{G}_r$ falls within its radius $\delta_j$. Coverage is
defined as the fraction of covered clusters:
{\small
\begin{equation}
    \mathrm{Coverage}_r
    =\frac{\bigl|\{\,j:\ \exists\,g_{r,k},\ \|g_{r,k}-\boldsymbol{\nu}_j\|_2\le\delta_j\,\}\bigr|}
    {J_r}\in[0,1],
    \label{eq:app-coverage}
\end{equation}}
where $J_r$ is the number of clusters discovered from the real set
$\mathcal{O}_r^{q}$ for the current query-level pair,
$j\in\{1,\ldots,J_r\}$ indexes a real cluster,
$\boldsymbol{\nu}_j$ is the centroid of cluster $j$, $\delta_j$ is its
radius, and $\|\cdot\|_2$ denotes Euclidean distance in the original
representation space. The condition $\exists\,g_{r,k}$ requires at least
one generated representation for level $r$ to lie sufficiently close to
$\boldsymbol{\nu}_j$ to hit that cluster. A larger Coverage value
therefore indicates richer Intra-Level diversity.

\figenlead{Implementation} We first cluster the real set $\mathcal{O}_r$,
letting the data determine the number of clusters for each $(q,r)$ pair
rather than fixing it globally. Specifically, we run
$k$-means~\citep{k_means2007} for each candidate cluster count
$J\in\{2,\dots,J_{\max}\}$ with $J_{\max}=8$, evaluate each clustering by
its silhouette value~\citep{rousseeuw1987silhouettes}, and select the
$J$ with the highest silhouette score as the final cluster number $J_r$.
This yields cluster centers $\{\boldsymbol{\nu}_1,\dots,
\boldsymbol{\nu}_{J_r}\}$. For each cluster $j$, its radius is defined as
\begin{equation}
    \delta_j=\frac{1}{|\mathcal{P}_j|}
    \sum_{o\in\mathcal{P}_j}\|o-\boldsymbol{\nu}_j\|_2.
    \label{eq:app-cluster-radius}
\end{equation}
This radius is the average distance from the centroid to its assigned
members. These quantities are then used in Eq.~\eqref{eq:app-coverage}. A single mean representation typically provides
limited cluster coverage, whereas multiple generated
representations can capture more diverse semantic
regions within the same relevance level.

\subsubsection{Silhouette Coefficient}
\label{app:metric-silhouette}
While Coverage measures diversity \emph{within} a
single relevance level, silhouette measures separability \emph{across}
levels: it evaluates whether representations from different relevance
levels remain distinguishable instead of collapsing into an overlapping
cloud. We use the silhouette coefficient~\citep{rousseeuw1987silhouettes},
where the cluster label of each point is its \emph{relevance level} $r$
rather than a $k$-means cluster. For a point $i$ at level $r$,
\begin{equation}
    s(i)=\frac{b(i)-a(i)}{\max\{a(i),b(i)\}},\qquad s(i)\in[-1,1],
    \label{eq:app-silhouette}
\end{equation}
where $a(i)$ is the mean distance from $i$ to the other points in the
\emph{same} level, measuring within-level compactness, and $b(i)$ is the
minimum, over all \emph{other} levels $r'\neq r$, of the mean distance
from $i$ to the points in level $r'$, measuring separation from the
nearest different level. Thus, $s(i)$ approaches $1$ when a point is
close to its own level and far from all other levels, and approaches $0$
when the levels overlap.

\figenlead{Implementation} The reported silhouette score averages $s(i)$
over all points, so a higher value indicates that the levels are both
internally compact and well separated. We compute it separately for the
original and FiGen representations. A FiGen silhouette close to the
original one indicates that level-conditioned generation preserves the
Inter-Level structure of the real data rather than blurring different
levels together.

\subsection{Metric Computation}
\label{app:mechanism-impl}
For all quantitative metrics, we use Euclidean distance
in the original $d$-dimensional representation space. The number of latent samples per relevance level is set to the default LVS configuration ($K=3$). MMD and Coverage are computed separately for each query--level pair $(q,r)$, where $r\in\mathcal{R}_{\mathrm{eval}}=\{0,1,2,3\}$. The Silhouette coefficient is computed across the four evaluated relevance levels for each query.
The resulting metrics are aggregated following the evaluation protocol described above.

\end{document}